\documentclass{l4dc2027}
\makeatletter
\def\ps@jmlrtps{\let\@mkboth\@gobbletwo
  \def\@oddfoot{}\let\@evenfoot\@oddfoot}
\renewcommand*{\@titlefoot}{}
\makeatother
\usepackage{times}
\usepackage{booktabs,microtype,xcolor}
\usepackage{bbm}
\usepackage[font=footnotesize]{caption}
\title[Certified Regions of Attraction via Fitted Value Iteration]{Learning Controllers with Certified Regions of Attraction via Fitted Value Iteration and Second-Order Taylor Bounds}

\coltauthor{\Name{Yasin Sonmez} \Email{yasin\_sonmez@berkeley.edu}\\
 \Name{Murat Arcak} \Email{arcak@berkeley.edu}\\
 \addr University of California, Berkeley}

\graphicspath{{figs/}}          

\newtheorem{assumption}{Assumption}

\newcommand{\relu}{\operatorname{relu}}
\newcommand{\E}{\mathbb E}
\newcommand{\R}{\mathbb R}
\newcommand{\1}{\mathbbm 1}

\begin{document}
\maketitle
\begin{abstract}
Existing numerical methods for control design with a certified region of attraction typically learn a controller and a separate Lyapunov function,
then spend substantial time verifying the Lyapunov decrease condition with a
neural-network verifier. We address this limitation through two complementary
contributions.
First, we develop a fast GPU verifier that bounds the Lyapunov decrease rate with
second-order Taylor models. For smooth networks and smooth dynamics, we observe that computing these bounds is
much faster than linear relaxations such as CROWN.
Applied to previously released networks, our
verifier certifies their regions in 4--10\,s instead of 21\,h (cart-pole).
Second, we enlarge certified regions by leveraging the fast verifier and two properties of optimal control: 1) along optimal trajectories, the value function decreases at a rate equal to the running cost; 2) for control-affine systems with suitable control costs, the optimal controller can be expressed explicitly in terms of the value function’s gradient.
Thus, a single network can 
serve as the value function, Lyapunov certificate, and controller.
We train this network using \emph{continuous fitted value iteration}, incorporating
the fast verifier as a counterexample oracle and adapting the training
state box to the certified region. Across 2-D, 4-D, and 6-D benchmarks,
our certified regions are 18--81{,}000 times larger than those of prior
work, with verification times of 13\,ms to 64\,s instead of seconds to hours.
Code: \url{https://github.com/YasinSonmez/fast-taylor-verifier}.
\end{abstract}


\section{Introduction}

A fundamental problem in control theory is 
to design controllers with a certified
region of attraction (ROA)---the set of initial conditions from which
trajectories converge to a point---that is as large as possible. 
Recent approaches learn neural Lyapunov functions $V$ alongside neural
controllers and use formal verification to establish stability over
continuous regions of the state space
\citep{chang2019nlc,yang2024lyapunov,shi2026ctbab,li2025zubov}.
Despite substantial progress, verification remains a major
bottleneck. The central condition,
$\dot V(x)=\nabla V(x)^\top f(x,\pi(x))<0$, must hold not only at sample points, but at every
state in the region excluding the set point. Verifying this
inequality is difficult because it couples the
network's gradient with nonlinear system dynamics. 

Existing
methods typically use neural-network verifiers based on linear
relaxations, such as $\alpha,\beta$-CROWN, together with
branch-and-bound refinement. When these bounds are too loose
to establish negativity, the state space must be subdivided
into increasingly small regions, potentially requiring an
enormous number of verification problems. For example,
\citet{li2025zubov} report 21 hours to certify a 4-D cart-pole
system, and their 6-D results rely on sampling rather than
verification over the whole region. Moreover, the mismatch between
sample-based training and exhaustive verification makes it
difficult to learn controllers with a large certified ROA.

Our first contribution in this paper is to address the verification bottleneck with a GPU-accelerated verifier that uses second-order
Taylor models to bound the Lyapunov decrease rate.
Rather than verifying network outputs alone or propagating
trajectories through time, our method computes state-dependent
directional derivatives and bounds their interaction with the
closed-loop dynamics. In particular, the drift and control
terms can nearly cancel, making their sum much smaller than
the individual terms. Bounding these terms separately can
lose the dependencies needed to establish negativity.
Instead, quadratic Taylor models preserve their shared
dependence on the state, with bounded interval remainders.
Combined with GPU-parallel branch and bound, this
substantially reduces verification cost on our benchmarks.

Our second contribution uses this fast verifier to improve
controller learning. Rather than learning separate
controller and Lyapunov networks, we exploit the connection
between optimal control and stability, whereby the Hamilton--Jacobi--Bellman (HJB) equation implies that an optimal value function
decreases along the trajectories of its optimal controller at the rate of the
running cost.
For control-affine systems with
suitable convex control costs, the corresponding 
controller can be expressed explicitly in terms of the value
function's gradient. Thus, a single neural network can
represent both a candidate Lyapunov function and its associated
controller. We learn this function using continuous fitted value iteration (cFVI)~\citep{lutter2023cfvi}, augmented with
bounded value fitting, gradient matching, and a Lyapunov
decrease loss. Although an approximate value function need
not satisfy the HJB equation exactly, its region of attraction is 
established independently by the verifier.

\begin{figure}[t!]
\centering
\includegraphics[width=\textwidth]{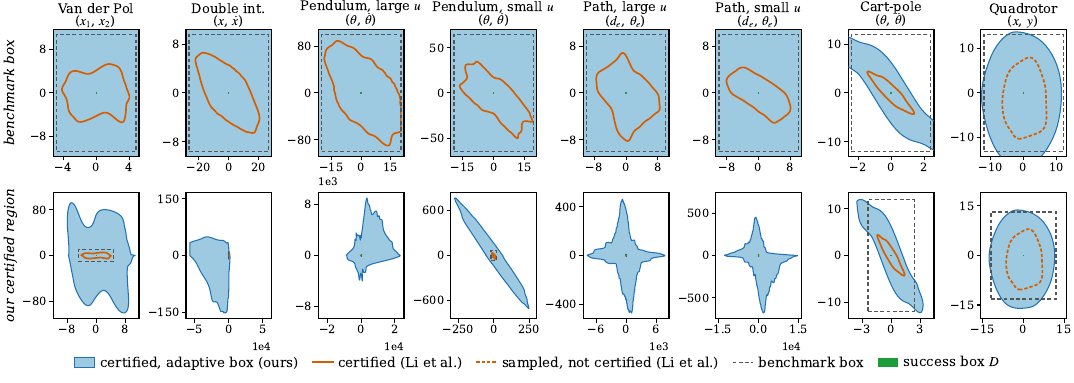}
\caption{Certified regions. Top: the benchmark box. Bottom: the box enclosing our certified region. Further planes:
Figure~\ref{fig:slices}.}\label{fig:boxfree}
\end{figure}

During training, the verifier identifies regions where it cannot prove Lyapunov decrease. We use these regions to guide further training and adapt the training domain as the certified region grows.
Our main contributions and results are:
\begin{itemize}\setlength{\itemsep}{2pt}
\item \textbf{Fast neural certificate verification} with second-order Taylor models on the GPU. On \citet{li2025zubov}'s
released networks, verification takes 4--10\,s instead of 21\,h on the 4-D cart-pole.
\item \textbf{A single network} trained by cFVI serves as the value function, the Lyapunov certificate and the controller, with the
verifier as the counterexample oracle.
\item \textbf{Much larger certified regions}: 18--81{,}000 times those of prior work on six 2-D benchmarks, 670 times on the
4-D cart-pole, and a certified region of volume $2\cdot10^8$ on a 6-D planar quadrotor, where prior work reports only a sampled
estimate; proofs take 13\,ms to 64\,s. 
\end{itemize}

\section{Related work}\label{sec:related}

\paragraph{Learning neural certificates}
Early approaches such as neural Lyapunov
control~\citep{chang2019nlc} and
FOSSIL~\citep{abate2021fossil,edwards2024fossil}
use counterexample-guided inductive synthesis (CEGIS):
a candidate certificate is trained on sampled states
and refined using counterexamples from a formal verifier.
Physics-informed approaches instead approximate Lyapunov
equations, notably Zubov's equation, to learn and verify
large regions of attraction~\citep{liu2024lyznet,liu2025pinn}.
For controller synthesis, Zubov-based learning has also
been combined with policy improvement~\citep{wang2024acpinn}. Recent methods more closely couple learning and verification.
\citet{yang2024lyapunov} develop a GPU-based framework for
neural controllers in discrete time, while
CT-BaB~\citep{shi2026ctbab} incorporates certified bounds
and branch-and-bound refinement during training.
For continuous-time systems, \citet{li2025zubov} jointly
learn a controller and Lyapunov function through
Zubov-inspired training and domain expansion, followed
by verification with neural-network linear relaxations.
\citet{junnarkar2026learning} use adversarial feedback
to jointly learn neural controllers and robust dissipativity
certificates, with $\alpha,\beta$-CROWN used for final
verification.

\paragraph{Value functions}
Under a positive-definite running cost, a value
function satisfying the Hamilton--Jacobi--Bellman (HJB)
equation decreases along the trajectories of its optimal
controller~\citep{bardi1997optimal}.
Continuous fitted value iteration (cFVI)~\citep{lutter2023cfvi}
uses this fact to learn value functions for control-affine
systems and derives controllers  from value gradients
without formal stability guarantees.
HJB-based learning has also been used to construct and verify
neural control Lyapunov functions and associated
controllers~\citep{liu2024verifiedclf}.
We build on cFVI, using verification feedback to learn a
value function whose greedy controller has a large
certified region.

\paragraph{Verification of neural certificates}
For continuous-time systems, verification requires bounding
the Lie derivative $\nabla V(x)^\top F(x)$ over a continuous
region. SMT solvers such as dReal~\citep{gao2013dreal}
can verify such nonlinear inequalities, but can be costly.
An alternative is linear bound propagation: CROWN and its
branch-and-bound extensions~\citep{zhang2018crown,wang2021betacrown}
construct bounds on neural computations and support
GPU-accelerated verification.
\citet{li2025zubov} extend these techniques to network
derivatives and the Lyapunov decrease condition.
For neural barrier functions, \citet{vertovec2025lbp}
bound network gradients and dynamics using linear
relaxations and combine them through McCormick bounds.
Set-based bounds have also been incorporated directly
into training neural barrier
certificates~\citep{kranzlmuller2026setbased}.

\paragraph{Higher-order bounds}
Taylor models represent nonlinear functions by polynomials
with bounded interval remainders, preserving dependencies
that can be lost in simpler
enclosures~\citep{makino2003taylor,althoff2018taylor}.
They are widely used in reachability tools, including 
Flow*~\citep{chen2013flowstar} and
POLAR~\citep{huang2022polar}, which bound sets of
trajectories over time.
\citet{shen2026diffreach} combine
Taylor-model flowpipes with linear neural-network bounds
for differentiable reachability;
\citet{entesari2026hitab} use higher-order
Taylor bounds for neural-network outputs.

Unlike these references, we prove a
Lie-derivative inequality over a  region without
propagating trajectories through time. Rather than bounding
the network gradient and dynamics separately, we evaluate
their interaction directly using second-order Taylor models.
We implement
this computation on the GPU and use it both for final
certification and to guide controller learning.

\section{Preliminaries}\label{sec:preliminaries}

\subsection{Problem setting and stability certification}\label{sec:prelim}
We consider stabilization of a known, smooth control-affine system
\begin{equation}
\dot x=a(x)+B(x)u,\quad x\in\R^n,\quad
u\in U=\textstyle\prod_{j=1}^m[\underline u_j,\overline u_j]\subset\R^m,
\label{eq:sys}
\end{equation}
where an interior input $u^\ast\in U$ satisfies
$a(0)+B(0)u^\ast=0$. A feedback controller $\pi$ with
$\pi(0)=u^\ast$ gives the closed-loop system
$\dot x=F_\pi(x)=a(x)+B(x)\pi(x)$ and trajectories $\xi(\cdot;x_0)$ from $x_0$.
We wish to certify a large subset of the region of attraction,
$\mathcal R_\pi=\{x_0:\lim_{t\to\infty}\xi(t;x_0)=0\}$.

Lyapunov decrease cannot be strict at the equilibrium, where
$\dot V(0)=0$. Following \citet{li2025zubov}, we exclude a
small inner sublevel set from the decrease test. Let $X=\{x:|x_i|\le\bar x_i\}$ be a state-space box
and $D\subset X$ a small neighborhood of the origin,
called the success set. The following conditions
certify that trajectories reach and remain in $D$.

\begin{theorem}[Sublevel-set certificate~\citep{li2025zubov}]
\label{thm:cert}
Let $V\in C^1(X)$ and $0<c_1<c$. Suppose
\begin{enumerate}\setlength{\itemsep}{0pt}
\item[(C1)] \textbf{Decrease:}
$\nabla V(x)^\top F_\pi(x)<0$
for all $x\in X$ with $c_1\le V(x)\le c$;

\item[(C2)] \textbf{Boundary invariance:}
$\nu(x)^\top F_\pi(x)<0$
on each facet $x_i=\pm\bar x_i$ of $X$ where $V(x)\le c$,
with $\nu$ the outward normal;

\item[(C3)] \textbf{Core containment:}
$\{x\in X:V(x)\le c_1\}\subseteq D$.
\end{enumerate}
Then $\Omega_c=\{x\in X:V(x)\le c\}$ is
forward invariant, and every trajectory starting
in $\Omega_c$ enters $\{x\in X:V(x)\le c_1\}$ in finite
time and remains there.
\end{theorem}
If, in addition, every trajectory starting in $\{x\in X:V(x)\le c_1\}$ converges to the origin, then
$\Omega_c\subseteq\mathcal R_\pi$. We verify this for all our certificates with a local proof (Section~\ref{sec:arch}, Appendix~\ref{app:local}).

\subsection{Optimal control and continuous fitted value iteration}
\label{sec:opt-control}
We construct the controller and certificate from
an approximate value function
for the undiscounted infinite-horizon
optimal control problem with the following cost.

\begin{assumption}[Separable cost]\label{ass:cost}
The running cost is
\begin{equation}
\ell(x,u)=q(x)+g(u),\label{eq:separable}
\end{equation}
where $q$ is continuous, $q(0)=0$, and
$q(x)>0$ for $x\ne0$. The action cost
$g(u)=\sum_j g_j(u_j)$ is nonnegative,
strictly convex, and satisfies $g(u^\ast)=0$.
\end{assumption}

The optimal value function is
\begin{equation*}
V^\ast(x)=\inf_{u(\cdot)}
\int_0^\infty\ell(\xi(t),u(t))\,dt,
\qquad
\dot\xi=a(\xi)+B(\xi)u,\quad \xi(0)=x.
\end{equation*}
Under the usual dynamic-programming regularity
conditions, a differentiable optimal value function $V=V^\ast$
satisfies the Hamilton--Jacobi--Bellman (HJB) equation
\begin{equation}
\min_{u\in U}\left[
\ell(x,u)+\nabla V(x)^\top
(a(x)+B(x)u)
\right]=0.\label{eq:hjb}
\end{equation}

The key benefit of control-affine dynamics and a
separable cost is that the minimizing controller
can be derived directly from the value gradient,
without learning a separate policy network.

\begin{proposition}[Greedy controller]\label{prop:greedy}
For a differentiable value function $V$,
define its greedy controller by
\begin{equation}
\pi_V(x)=\arg\min_{u\in U}
\left[g(u)+\nabla V(x)^\top B(x)u\right].
\label{eq:greedy}
\end{equation}
Under Assumption~\ref{ass:cost}, the minimizer is
unique. If each $g_j$ is differentiable on the
interior of its input interval, with its derivative
ranging from $-\infty$ to $+\infty$, then
$\pi_{V,j}(x)=
(g_j')^{-1}\!\left(
-b_j(x)^\top\nabla V(x)\right)$,
where $b_j(x)$ is the $j$th column of $B(x)$.
\end{proposition}

We follow cFVI in choosing $g$ leading to
a smooth bounded minimizer. Specifically, 
the Bregman-divergence cost (Appendix~\ref{app:cost}) yields
\begin{equation}
\pi_{V,j}(x)=u_{{\rm mid},j}+u_{\max,j}
\tanh\!\left(y_j^\ast-k_j
b_j(x)^\top\nabla V(x)\right),
\label{eq:tanh}
\end{equation}
where $u_{{\rm mid},j}$ and $u_{\max,j}$ are the center
and half-width of the input interval,
$y_j^\ast$ ensures $\pi_V(0)=u^\ast$ when
$\nabla V(0)=0$, and $k_j$ depends on
the input weight $R_j=g_j''(u_j^\ast)$.
The controller~\eqref{eq:tanh}  satisfies the
input limits by construction, and its smoothness enables the Taylor-model verifier in Section~\ref{sec:verify}. 

cFVI approximates $V^\ast$ with a network
$V_\theta$ by fitting to
finite-horizon Bellman targets. Starting from state $x$,
we roll out its greedy controller
$\pi_{V_\theta}$ for a horizon $T$ and compute
\begin{equation}
\hat V(x)=
\int_0^T\ell\big(\xi(t),
\pi_{V_\theta}(\xi(t))\big)\,dt
+V_\theta\big(\xi(T)\big),
\quad
\dot\xi=F_{\pi_{V_\theta}}(\xi),\
\xi(0)=x.
\label{eq:target}
\end{equation}
At $V_\theta=V^\ast$, the HJB equation gives $\hat V=V^\ast$. Even when $V_\theta$ only approximates the HJB solution, we independently certify a region of attraction for the resulting controller.

\paragraph{The value function as a certificate}\label{sec:learn}

The HJB equation provides a direct connection between optimal
control and Lyapunov stability. 
Under Assumption~\ref{ass:cost}, if $V\in C^1$
satisfies~\eqref{eq:hjb} on a set $\Omega$, then
\begin{equation}
\dot V(x)=\nabla V(x)^\top F_{\pi_V}(x)
=-\ell(x,\pi_V(x))\le-q(x),
\label{eq:identity}
\end{equation}
for all $x\in\Omega$. In particular, $\dot V(x)<0$
for every $x\in\Omega\setminus\{0\}$.

\section{Methodology}

\paragraph{Cost design}
We choose a quadratic state cost and the smooth
action cost of Section~\ref{sec:opt-control}:
\begin{equation}
\ell(x,u)=
\underbrace{\textstyle\sum_i(x_i/\sigma_i)^2}_{q(x)}
+\underbrace{g(u)}_{\text{action cost}}
\label{eq:cost}
\end{equation}
where $\sigma_1,\ldots,\sigma_n$
normalize the state coordinates and remain fixed
as the training box $X$ changes.

\paragraph{Value function architecture}\label{sec:arch}
We parameterize the value function as
\begin{equation}
V_\theta(x)=x^\top Px\,
\exp\!\big(s_\theta(x\oslash\sigma)-s_\theta(0)\big).
\label{eq:arch}
\end{equation}
Here $s_\theta$ is a neural network, and
$\oslash$ denotes elementwise division. $P\succ0$ is the stabilizing LQR value matrix
for the linearized system and the quadratic
approximation of~\eqref{eq:cost} (Appendix~\ref{app:cost}).

With this parameterization, 
$V_\theta$ is positive definite by construction.
Near the
equilibrium,
$V_\theta(x)=x^\top Px+O(\|x\|^3)$,
so the greedy controller agrees to first order
with the corresponding LQR controller. 
Hence, the origin is
locally exponentially stable under a standard stabilizability assumption. 
We 
certify---using the quadratic Lyapunov function
$x^\top Px$---an invariant ellipsoid containing the
inner core $\{V_\theta\le c_1\}$, in which
trajectories converge to the origin
(Appendix~\ref{app:local}).
Combined with Theorem~\ref{thm:cert}, this
establishes that every certified set $\Omega_c$
is a region of attraction of the origin.

\subsection{Verifier-guided training and adaptive state box}\label{sec:loss}\label{sec:box}

We train the value network by alternating cFVI updates with verification. The verifier identifies regions where the current certificate is difficult to establish; these regions guide subsequent training and determine the level set and state box explored next. 
Algorithm~\ref{alg:train} summarizes the procedure, where $c_1=\zeta\underline V_\theta(\partial D)$ is a fraction $\zeta<1$ of a certified lower bound of $V_\theta$ on the boundary of $D$; Appendix~\ref{app:loss} gives its implementation and Table~\ref{tab:params} lists the settings.

\paragraph{Training objective}
For the rollout targets $\hat V$ in~\eqref{eq:target} and gradient targets $\hat g$ computed from the same trajectories, we minimize
\begin{equation}
L(\theta)=\E_x\Big[\underbrace{\rho_\tau(\hat W-W_\theta)}_{\text{value fit}}
+\underbrace{\beta e^{-\beta\hat V}\|\sigma\odot(\nabla V_\theta-\hat g)\|_1}_{\text{gradient fit}}+\lambda\underbrace{\1_{\mathcal H}(x)\relu\!\big(\dot V_\theta/(\alpha\ell)+1\big)}_{\text{decrease penalty}}\Big],
\label{eq:loss}
\end{equation}
where $W_\theta=1-e^{-\beta V_\theta}$, $\hat W=1-e^{-\beta\hat V}$, $\beta=1/\max_{|x_i|\le\sigma_i,u\in U}\ell(x,u)$, and $\rho_\tau(e)=2[\tau\relu(e)+(1-\tau)\relu(-e)]$. Here $\dot V_\theta=\nabla V_\theta^\top F_{\pi_{V_\theta}}$, $\ell=\ell(x,\pi_{V_\theta}(x))$, $\odot$ denotes elementwise multiplication, and $\mathcal H=\{x\in X:V_\theta(x)\le c_2\}\setminus\{x\in D:V_\theta(x)\le c_1\}$.

The three terms address complementary objectives. \emph{Value fitting} uses the bounded transform $W$, so large rollout costs cannot dominate the regression; $\hat V=\infty$ maps to $\hat W=1$. Choosing $\tau>1/2$ penalizes underestimation more strongly, favoring $V_\theta(x)\ge\hat V(x)$, the finite-horizon decrease inequality. \emph{Gradient fitting} is needed because both the controller~\eqref{eq:tanh} and its Lie derivative depend on $\nabla V_\theta$, which value fitting alone need not recover; its weight follows the derivative of the value transform. Finally, the \emph{decrease penalty} encourages $\dot V_\theta\le-\alpha\ell$ where certification is sought; it is measured in units of the required decrease $\alpha\ell$, so it has the same scale near the goal as far from it. This is stronger than the strict negativity required by Theorem~\ref{thm:cert} and is compatible with the exact HJB identity~\eqref{eq:identity}. The loss is evaluated at sampled states while the final verifier provides a certificate.

\begin{algorithm2e}[t]
\small
\caption{Verifier-guided training and adaptive state box. Details: Appendix~\ref{app:loss}.}\label{alg:train}
\DontPrintSemicolon
\KwIn{dynamics~\eqref{eq:sys}, cost~\eqref{eq:cost} with scales $\sigma$, success set $D$}
\KwOut{verified network $V_{\theta^\star}$, box $X^\star$, and level $c^\star$}
Initialize $V_\theta$ by~\eqref{eq:arch}, $X\gets\{|x_i|\le\sigma_i\}$, archive $\mathcal A\gets\emptyset$, and best volume $v^\star\gets0$\;
Initialize $c_1\gets\zeta\,\underline V_\theta(\partial D)$ and $c_2$ from an initial batch in $X$; set $c_{\rm f}\gets c_2$, $c^\star\gets0$\;
\For{$k=0,\ldots,N-1$}{
  Sample $\mathcal S_k$: uniform states, level states at $c_{\rm f}$, and active points from $\mathcal A$\;
  Compute $\hat V$ and $\hat g$ from greedy rollouts, holding targets fixed for the update\;
  \If{$k\bmod K_o=0$}{
    Set $c_1\gets\zeta\,\underline V_\theta(\partial D)$; query the verifier at $(X,c_1,c_2)$\;
    Archive unresolved boxes; obtain $c_{\rm cex}$ and estimate candidate volume $v$\;
    \If{the candidate volume sufficiently exceeds $v^\star$}{
      Run the full proof from $c_{\rm cex}$; update $(\theta^\star,X^\star,c^\star,v^\star)$ only if it succeeds and does not decrease the volume\;
    }
    Roll back to $\theta^\star$ if progress falls below the rollback threshold\;
    Set $c_2\gets\min\{(1+\gamma)c_{\rm cex},c_{\rm top}\}$ and $c_{\rm f}\gets\max\{c_2,(1+\gamma)c^\star\}$\;
    Update $X$ from rays intersecting $V_\theta=c_{\rm f}$, retaining $\{|x_i|\le\sigma_i\}$\;
  }
  Take $N_{\rm s}$ optimization steps on~\eqref{eq:loss}\;
}
\Return{$(\theta^\star,X^\star,c^\star)$, after a fresh proof on $X^\star$}
\end{algorithm2e}

\paragraph{Training states and verification feedback}
Each iteration draws states uniformly from $X$, near a value level, and from an archive of difficult verification boxes. For level-set sampling, we estimate where a random ray from the origin meets $V_\theta=c_{\rm f}$ and sample both inside and beyond that point. This concentrates training near the boundary. 
We use $c_{\rm f}=\max\{c_2,(1+\gamma)c^\star\}$, where $c^\star$ is the best fully verified level, so exploration continues beyond the current certificate. Every $K_o$ iterations, the verifier checks the conditions of Proposition~\ref{prop:boxes} at level $c_2$ without lowering it. It returns boxes containing sampled violations or inconclusive bounds, which are archived and revisited during training. Each box also suggests a level below which it could be excluded; the smallest such value, $c_{\rm cex}$, estimates a feasible level but is \emph{not} itself a certificate, since the oracle can stop before covering the domain. We set $c_2=\min\{(1+\gamma)c_{\rm cex},c_{\rm top}\}$, with $c_{\rm top}$ limiting extrapolation beyond the sampled values.

\paragraph{Adapting the state box}
A fixed verification box can truncate the region, whereas a box much larger than the explored region wastes sampling and verification effort. After an oracle call, we estimate the extents of $\{V_\theta\le c_{\rm f}\}$ along sampled rays on which it closes within twice the current box and choose the smallest axis-aligned box containing these samples and the initial box $\{|x_i|\le\sigma_i\}$.

\pagebreak

\subsection{Verification}\label{sec:verify}

\paragraph{Bounding conditions on boxes}
We prove inequalities of the form $f(x)<0$ on a box
$\mathcal B$ by computing a sound upper bound
$\overline f(\mathcal B)\ge\sup_{x\in\mathcal B}f(x)$.
A negative upper bound proves the inequality; otherwise,
the box is subdivided and tested again. This branch-and-bound
procedure depends critically on bound tightness: uniformly
halving all sides of an $n$-dimensional box creates $2^n$
subboxes. CROWN~\citep{zhang2018crown} obtains bounds by
enclosing neuron activations between affine functions and
propagating these relaxations through the network. We instead
retain quadratic dependence on the input within each box.

\begin{assumption}[Smoothness]\label{ass:smooth}
The drift $a$ and input vector fields $b_j$
are compositions of elementary smooth functions. The value network uses
smooth activations. This assumption permits the certified
second-order Taylor bounds used by the verifier.
\end{assumption}

\begin{definition}[Second-order Taylor model]\label{def:tm}
For $\mathcal B=\{x_0+d:|d_i|\le h_i\}$, a Taylor model
represents a scalar function by a quadratic polynomial
and a bounded remainder. A tuple $(y_0,L,Q,r)$ is a Taylor model of $y$ on
$\mathcal B$ if, for every $|d|\le h$,
\begin{equation}
y(x_0+d)=y_0+L^\top d+d^\top Qd+\epsilon(d),
\qquad |\epsilon(d)|\le r.
\label{eq:tm}
\end{equation}
\end{definition}

\noindent
\textbf{Taylor-model arithmetic~\citep{makino2003taylor}:}  We propagate second-order Taylor models through the dynamics, controller, and value network, retaining polynomial terms up to degree two and enclosing discarded terms with interval remainders. The resulting quadratic polynomials are bounded over each box to obtain upper and lower function bounds. Appendix~\ref{app:verify} gives the arithmetic rules, remainder bounds, and polynomial-bound refinements.

\pagebreak

\begin{proposition}[Box conditions]\label{prop:boxes}
Let $\underline f(\mathcal B)$ and
$\overline f(\mathcal B)$ denote computed bounds.
For the decrease test, let $\overline{\dot V}_{\le c}(\mathcal B)$ denote a valid upper bound on $\dot V$ over $\mathcal B\cap\{V\le c\}$. The conditions of Theorem~\ref{thm:cert} can then be checked on finite covers of $X$ and its faces.
Suppose boxes $\mathcal B$ cover $X$ and boxes
$\mathcal B_f$ cover each face of $X$. If every
$\mathcal B$ satisfies at least one of
\begin{enumerate}\setlength{\itemsep}{0pt}
\item[(P1)] \textbf{Outside:}
$\underline V(\mathcal B)>c$;

\item[(P2)] \textbf{Inner core:}
$\mathcal B\subseteq D$ and
$\overline V(\mathcal B)<c_1$;

\item[(P3)] \textbf{Decrease:}
$\overline{\dot V}_{\le c}(\mathcal B)<0$ and
$(\mathcal B\subseteq D\ \text{or}\
\underline V(\mathcal B)>c_1)$,
\end{enumerate}
and every face box $\mathcal B_f$ satisfies
$\underline V(\mathcal B_f)>c$ or
$\overline{\nu^\top F_\pi}(\mathcal B_f)<0$,
then (C1)--(C3) hold.
\end{proposition}

\begin{proof}
Any point with $c_1\le V\le c$ must belong to a
box of type (P3), proving (C1). The face tests
give (C2). A point with $V\le c_1$ outside $D$
satisfies none of (P1)--(P3), which proves (C3).
\end{proof}

The verifier refines boxes that satisfy no test,
including separate lower-dimensional boxes on the
faces of $X$. If a box remains undecided at the
minimum resolution, the candidate level $c$ can
be lowered below a certified lower bound of $V$
on that box, excluding it from the region.
Violations at box centers are handled
by further refinement and level reduction.
Previously proved boxes remain valid when $c$
decreases (with $c>c_1$). Appendix~\ref{app:verify}
gives the splitting rule and refinements.

\begin{figure}[t]
\centering
\includegraphics[width=\textwidth]{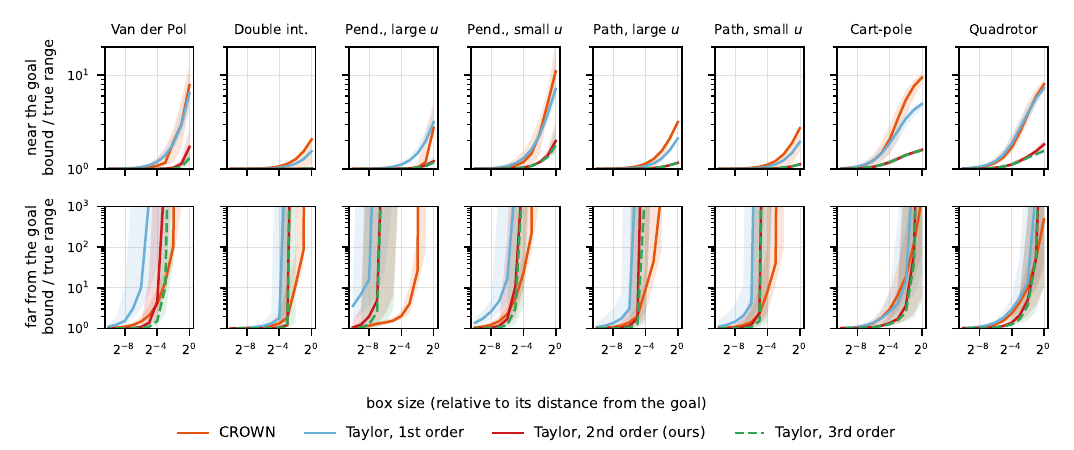}
\caption{Tightness of bounds on $\dot V$: bound width divided by an estimated within-box range, versus box width relative to distance from the goal. Curves show medians and quartiles over 128 boxes per panel. Second- and third-order Taylor models are tightest on the tested near-goal boxes (top). CROWN 
performs better on wide boxes farther away (bottom).}\label{fig:neargoal}
\end{figure}

\paragraph{Why second-order Taylor models?}
Bounding the Lyapunov decrease rate is difficult because the network gradient, dynamics, and feedback all depend on the same state. Their contributions can partially cancel; relaxing them separately may lose the dependence needed to establish negativity. We therefore propagate second-order Taylor models through the Lie-derivative computation, retaining quadratic dependence on the state within each box. This is particularly useful near the equilibrium, where $\dot V$ has a quadratic leading term. 
A quadratic model stores $2+n+n(n+1)/2$ coefficients per quantity (16 in 4-D and 29 in 6-D) and can be propagated forward, making it practical for our low-dimensional benchmarks. On wide boxes, linear relaxations can be tighter, whereas third-order models have higher per-box cost. Figure~\ref{fig:neargoal} and Table~\ref{tab:bounds} quantify these tradeoffs.

\begin{table}[t]
\centering\scriptsize\setlength{\tabcolsep}{3.5pt}
\caption{Comparison on the same networks (one per system, from an earlier training run). Bold denotes the fastest PyTorch or CUDA time; the final column is the CROWN-to-second-order-CUDA time ratio. --: not run; all runs use one RTX 5090.}\label{tab:bounds}
\resizebox{\textwidth}{!}{\begin{tabular}{@{}lrrrrrrrrrrrr@{}}\toprule
 & \multicolumn{2}{c}{CROWN} & \multicolumn{3}{c}{Taylor, 1st order} & \multicolumn{3}{c}{Taylor, 2nd order (ours)} & \multicolumn{3}{c}{Taylor, 3rd order} & Speedup $\times$\\
\cmidrule(lr){2-3}\cmidrule(lr){4-6}\cmidrule(lr){7-9}\cmidrule(lr){10-12}
System & boxes & time & boxes & PyTorch & CUDA & boxes & PyTorch & CUDA & boxes & PyTorch & CUDA & CROWN / ours\\\midrule
Van der Pol & 32.8k & 7.5\,s & 148.4k & 906\,ms & 24\,ms & 10.8k & \textbf{413\,ms} & \textbf{13\,ms} & 6.4k & 600\,ms & 15\,ms & 574$\times$\\
Double integrator & 68.6k & 11.7\,s & 88.7k & 970\,ms & 26\,ms & 18.2k & \textbf{658\,ms} & \textbf{20\,ms} & 14.2k & 961\,ms & 26\,ms & 584$\times$\\
Pendulum, large torque & 33.3k & 10.8\,s & 2.21M & 7.2\,s & 118\,ms & 409.8k & \textbf{1.2\,s} & \textbf{38\,ms} & 172.3k & 1.5\,s & 88\,ms & 284$\times$\\
Pendulum, small torque & 91.7k & 12.0\,s & 217.8k & 1.1\,s & 30\,ms & 45.7k & \textbf{628\,ms} & \textbf{20\,ms} & 33.1k & 918\,ms & 32\,ms & 600$\times$\\
Path tracking, large torque & 66.3k & 12.0\,s & 1.30M & 4.5\,s & 78\,ms & 145.5k & \textbf{776\,ms} & \textbf{23\,ms} & 156.6k & 1.4\,s & 78\,ms & 520$\times$\\
Path tracking, small torque & 452.8k & 34.9\,s & 5.65M & 18.1\,s & 289\,ms & 836.3k & \textbf{2.3\,s} & \textbf{59\,ms} & 848.4k & 4.8\,s & 353\,ms & 591$\times$\\
Cart-pole (4-D) & 83.84M & 826\,s & 37.69M & 89.7\,s & 671\,ms & 2.67M & \textbf{4.6\,s} & \textbf{72\,ms} & 1.84M & 14.4\,s & 148\,ms & 11{,}473$\times$\\
Quadrotor (6-D) & -- & -- & 12.75G & -- & 716\,s & 817.65M & \textbf{2{,}798\,s} & \textbf{45.2\,s} & -- & -- & -- & --\\
\bottomrule\end{tabular}
}
\end{table}

\paragraph{Implementation}
We evaluate the dynamics, directional derivatives, and rate tests in three fused CUDA kernels, processing approximately $2\cdot10^7$ boxes per second in 6-D. Our bounds are valid in exact arithmetic; we evaluate them in float32 with a relative margin $\varepsilon_{\rm m}$ (Appendix~\ref{app:verify}) rather than outward rounding. Table~\ref{tab:ablation} isolates the contribution of the bound refinements.

\section{Experiments}\label{sec:exp}

\paragraph{Experimental setup}
We use the dynamics and input limits of \citet{li2025zubov}: six 2-D systems, a 4-D cart-pole, and a 6-D planar quadrotor. The success set is $D=\varepsilon_D X_{\rm b}$, with $X_{\rm b}$ the benchmark box. Settings are shared across all systems except for network width/depth and the small-torque pendulum's slower target-network update (Table~\ref{tab:params}). We measure verifier runtime on one RTX 5090.

\paragraph{Verification of existing neural certificates}
To isolate verification from learning, we apply our verifier to the 35 released networks of \citet{li2025zubov} for the six 2-D systems and the cart-pole, retaining their controllers, certificates, and proof conditions. All pass our numerical verification checks, with volumes comparable to those originally reported (Table~\ref{tab:boxfree}, left). The reported times decrease from seconds to milliseconds in 2-D and from 21 hours to seconds on cart-pole. Because those published timings use different hardware, we separately compare bound implementations on the same GPU in Table~\ref{tab:bounds}.
\begin{table}[t!]
\centering\scriptsize\setlength{\tabcolsep}{4pt}
\caption{Certified-set volumes (median [min--max] over seeds) and verification times (mean $\pm$ std). Left: five seeds from \citet{li2025zubov}, checked by our verifier. Right: our three seeds. $\times$Li is the ratio of median volumes. $^\ast$Li et al.'s quadrotor volume is estimated by sampling.}\label{tab:boxfree}
\resizebox{\textwidth}{!}{\begin{tabular}{@{}lrrrrrrrr@{}}\toprule
 & \multicolumn{4}{c}{Li et al.'s networks} & \multicolumn{4}{c}{Our method}\\\cmidrule(lr){2-5}\cmidrule(lr){6-9}
 & & \multicolumn{3}{c}{Proof time} & &  & & \\\cmidrule(lr){3-5}
System & Volume & CROWN & Our verifier & Speedup & Volume & In their box & Proof time & $\times$Li\\\midrule
Van der Pol & 59\,[53--64] & 3.9\,s & {\boldmath\bfseries $10\pm1$\,ms} & 391$\times$ & {\boldmath\bfseries 1{,}095\,[1{,}061--2{,}361]} & 207 & $13\pm2$\,ms & 18$\times$\\
Double integrator & 294\,[289--313] & 3.0\,s & {\boldmath\bfseries $11\pm0$\,ms} & 272$\times$ & {\boldmath\bfseries 2.41\,[1.81--7.30]$\cdot10^{6}$} & 1{,}014 & $19\pm2$\,ms & 8{,}177$\times$\\
Pendulum, large torque & 3{,}558\,[2{,}385--4{,}040] & 3.6\,s & {\boldmath\bfseries $13\pm2$\,ms} & 269$\times$ & {\boldmath\bfseries 2.89\,[1.59--10.35]$\cdot10^{8}$} & 8{,}000 & $559\pm346$\,ms & 81{,}269$\times$\\
Pendulum, small torque & 1{,}243\,[349--1{,}299] & 3.9\,s & {\boldmath\bfseries $11\pm0$\,ms} & 344$\times$ & {\boldmath\bfseries 42{,}511\,[42{,}016--123{,}711]} & 4{,}911\,[4{,}902--4{,}977] & $17\pm2$\,ms & 34$\times$\\
Path tracking, large torque & 122\,[120--133] & 3.8\,s & {\boldmath\bfseries $10\pm1$\,ms} & 389$\times$ & {\boldmath\bfseries 2.06\,[1.34--3.43]$\cdot10^{6}$} & 400 & $102\pm4$\,ms & 16{,}808$\times$\\
Path tracking, small torque & 78\,[55--83] & 3.7\,s & {\boldmath\bfseries $11\pm1$\,ms} & 346$\times$ & {\boldmath\bfseries 2.08\,[0.62--7.11]$\cdot10^{6}$} & 400 & $179\pm161$\,ms & 26{,}687$\times$\\
\midrule Cart-pole (4-D) & 318\,[242--332] & 76{,}443\,s & {\boldmath\bfseries $6.2\pm2.4$\,s} & 12{,}310$\times$ & {\boldmath\bfseries 2.13\,[1.85--2.59]$\cdot10^{5}$} & 7{,}651\,[7{,}527--7{,}652] & $324\pm22$\,ms & 670$\times$\\
Planar quadrotor & 6.29\,[1.13--14.77]$\cdot10^{6}$$^\ast$ & -- & -- & -- & {\boldmath\bfseries 2.17\,[1.52--2.70]$\cdot10^{8}$} & 2.11\,[1.49--2.60]$\cdot10^{8}$ & $64.2\pm10.3$\,s & 34$\times$$^\ast$\\
\bottomrule\end{tabular}
}
\end{table}

\paragraph{Second-order Taylor models versus CROWN}
Table~\ref{tab:bounds} compares the bounds within the same branch-and-bound procedure, starting from the same target levels.
Second-order Taylor models give the fastest proofs in both PyTorch and CUDA. In comparison, first order requires 4.8--16 times more boxes and 1.3--16 times longer in CUDA; third order sometimes reduces the box count but is 1.2--6.0 times slower because its evaluations cost more. The advantage is not uniform in bound tightness: second order performs best near the equilibrium on the tested boxes (Figure~\ref{fig:neargoal}, top), while CROWN often needs fewer boxes far from the goal, particularly on systems with very large angular ranges. Nevertheless, its per-box overhead is substantially higher in this implementation. Across the benchmarks, second order is 9--180 times faster than the compared CROWN implementation in PyTorch, and the second-order CUDA verifier is 280--11{,}000 times faster.

\paragraph{Learning larger certified regions}
We next evaluate the complete procedure, including verifier feedback and the adaptive state box. Table~\ref{tab:boxfree} reports regions 18--81{,}000 times larger than those of \citet{li2025zubov} on the six 2-D systems and approximately 670 times larger on cart-pole (2.2--5.1 and 24 times inside the benchmark box). On the 6-D quadrotor, we verify a volume of $2\cdot10^8$, whereas the earlier result was evaluated only by sampling. Our mean verification times range from 13\,ms to 64\,s. Figure ~\ref{fig:boxfree} shows representative two-dimensional slices.

\paragraph{Effect of the adaptive state box}
We choose an adaptive box because the benchmark box limits the proof: with the benchmark box, we observed the certified level set touching its faces, so the level could not grow further. Expansion therefore contributes to the volume gains: our learned regions usually reach beyond the original benchmark boxes (Table~\ref{tab:boxes}). For a like-for-like domain comparison, Table~\ref{tab:boxfree} also reports the certified volume inside the benchmark box: it is 2.2--5.1 times that of \citet{li2025zubov} on the 2-D systems and 24 times on cart-pole, and on five of the six 2-D systems every seed certifies the entire benchmark box, so the box itself bounds this ratio. Benchmark angles are unwrapped, so some larger regions include multiple revolutions.

\paragraph{Verification beyond Lyapunov functions}
Appendix~\ref{app:cbf} tests the same bounding approach on released neural control barrier functions from \citet{vertovec2025lbp}. On cases verified by both methods, our PyTorch implementation is 2.6--81 times faster.

\section{Limitations and conclusion}

We introduced a GPU-parallel second-order Taylor-model
verifier that 
bounds neural Lyapunov decrease
conditions and applies independently of the learning
method. Integrating this verifier with continuous
fitted value iteration, we learn a single value network
that defines both a Lyapunov certificate and a smooth
controller. Across 2-D, 4-D, and 6-D benchmarks,
our approach substantially accelerates verification
and certifies considerably larger regions
than prior methods. Our verifier requires known, smooth dynamics and
networks, and its computational cost grows with state
dimension due to the quadratic size of Taylor models
and branch-and-bound refinement. Our learning method
additionally assumes control-affine dynamics and
separable control costs. Outward rounding would make the certificates rounding-rigorous; we leave it to future work.

\subsection*{Generative AI Use}
Generative AI tools were used to assist with research
ideation, mathematical derivations and proofs, coding
and experimental implementation, literature review,
and writing and editing. The authors reviewed and
validated the AI-assisted content and take full
responsibility for the final manuscript.

\bibliography{refs}

@article{li2025zubov,
  title={Two-Stage Learning of Stabilizing Neural Controllers via {Z}ubov Sampling and Iterative Domain Expansion},
  author={Li, Haoyu and Zhong, Xiangru and Hu, Bin and Zhang, Huan},
  journal={Advances in Neural Information Processing Systems},
  volume={38},
  pages={73980--74009},
  year={2026}
}

@InProceedings{lutter2023cfvi,
  title = 	 {Value Iteration in Continuous Actions, States and Time},
  author =       {Lutter, Michael and Mannor, Shie and Peters, Jan and Fox, Dieter and Garg, Animesh},
  booktitle = 	 {Proceedings of the 38th International Conference on Machine Learning},
  pages = 	 {7224--7234},
  year = 	 {2021},
  editor = 	 {Meila, Marina and Zhang, Tong},
  volume = 	 {139},
  series = 	 {Proceedings of Machine Learning Research},
  month = 	 {18--24 Jul},
  publisher =    {PMLR}
}

@article{chang2019nlc,
  title={Neural {L}yapunov control},
  author={Chang, Ya-Chien and Roohi, Nima and Gao, Sicun},
  journal={Advances in neural information processing systems},
  volume={32},
  year={2019}
}

@inproceedings{yang2024lyapunov,
author = {Yang, Lujie and Dai, Hongkai and Shi, Zhouxing and Hsieh, Cho-Jui and Tedrake, Russ and Zhang, Huan},
title = {{L}yapunov-stable neural control for state and output feedback: a novel formulation},
year = {2024},
booktitle = {Proceedings of the 41st International Conference on Machine Learning}
}

@InProceedings{shi2026ctbab,
  title = 	 {Certified Training with Branch-and-Bound for {L}yapunov-stable Neural Control},
  author =       {Shi, Zhouxing and Li, Haoyu and Hsieh, Cho-Jui and Zhang, Huan},
  booktitle = 	 {Proceedings of The 8th Annual Learning for Dynamics and Control Conference},
  pages = 	 {788--808},
  year = 	 {2026},
  volume = 	 {331},
  series = 	 {Proceedings of Machine Learning Research},
  publisher =    {PMLR},
}

@article{liu2025pinn,
  title={Physics-informed neural network {L}yapunov functions: {PDE} characterization, learning, and verification},
  author={Liu, Jun and Meng, Yiming and Fitzsimmons, Maxwell and Zhou, Ruikun},
  journal={Automatica},
  volume={175},
  pages={112193},
  year={2025},
  publisher={Elsevier}
}

@article{wang2024acpinn,
  title={Actor--critic physics-informed neural {L}yapunov control},
  author={Wang, Jiarui and Fazlyab, Mahyar},
  journal={IEEE Control Systems Letters},
  volume={8},
  pages={1751--1756},
  year={2024},
  publisher={IEEE}
}

@article{makino2003taylor,
  title={{T}aylor models and other validated functional inclusion methods},
  author={Makino, Kyoko and Berz, Martin},
  journal={International Journal of Pure and Applied Mathematics},
  volume={6},
  pages={239--316},
  year={2003},
  publisher={Academic Publications}
}

@inproceedings{huang2022polar,
  title={{POLAR}: A polynomial arithmetic framework for verifying neural-network controlled systems},
  author={Huang, Chao and Fan, Jiameng and Chen, Xin and Li, Wenchao and Zhu, Qi},
  booktitle={International Symposium on Automated Technology for Verification and Analysis},
  pages={414--430},
  year={2022},
  organization={Springer}
}

@article{zhang2018crown,
  title={Efficient neural network robustness certification with general activation functions},
  author={Zhang, Huan and Weng, Tsui-Wei and Chen, Pin-Yu and Hsieh, Cho-Jui and Daniel, Luca},
  journal={Advances in neural information processing systems},
  volume={31},
  year={2018}
}

@book{bardi1997optimal,
  title={Optimal control and viscosity solutions of {H}amilton-{J}acobi-{B}ellman equations},
  author={Bardi, Martino and Dolcetta, Italo Capuzzo and others},
  volume={12},
  year={1997},
  publisher={Springer}
}

@article{kranzlmuller2026setbased,
  author  = {Kranzlm{\"u}ller, Miriam and Koller, Lukas and Ladner, Tobias and Althoff, Matthias},
  title   = {Set-Based Training of Neural Barrier Certificates for Safety Verification of Dynamical Systems},
  journal = {arXiv preprint arXiv:2605.02526},
  year    = {2026}
}

@InProceedings{vertovec2025lbp,
  title = 	 {Scalable Verification of Neural Control Barrier Functions Using Linear Bound Propagation},
  author =       {Vertovec, Nikolaus and Mathiesen, Frederik Baymler and Badings, Thom and Laurenti, Luca and Abate, Alessandro},
  booktitle = 	 {Proceedings of The 8th Annual Learning for Dynamics and Control Conference},
  pages = 	 {1638--1662},
  year = 	 {2026},
  editor = 	 {Sukhatme, Gaurav and Lindemann, Lars and Tu, Stephen and Wierman, Adam and Atanasov, Nikolay},
  volume = 	 {331},
  series = 	 {Proceedings of Machine Learning Research},
  month = 	 {17--19 Jun},
  publisher =    {PMLR},
}

@inproceedings{liu2024lyznet,
  title={Tool {LyZNet}: A lightweight {P}ython tool for learning and verifying neural {L}yapunov functions and regions of attraction},
  author={Liu, Jun and Meng, Yiming and Fitzsimmons, Maxwell and Zhou, Ruikun},
  booktitle={Proceedings of the 27th ACM International Conference on Hybrid Systems: Computation and Control},
  pages={1--8},
  year={2024}
}

@inproceedings{abate2021fossil,
  title={{FOSSIL}: a software tool for the formal synthesis of {L}yapunov functions and barrier certificates using neural networks},
  author={Abate, Alessandro and Ahmed, Daniele and Edwards, Alec and Giacobbe, Mirco and Peruffo, Andrea},
  booktitle={Proceedings of the 24th international conference on hybrid systems: computation and control},
  pages={1--11},
  year={2021}
}

@inproceedings{edwards2024fossil,
  title={{Fossil} 2.0: Formal certificate synthesis for the verification and control of dynamical models},
  author={Edwards, Alec and Peruffo, Andrea and Abate, Alessandro},
  booktitle={Proceedings of the 27th ACM international conference on hybrid systems: computation and control},
  pages={1--10},
  year={2024}
}

@inproceedings{gao2013dreal,
  title={{dReal}: An {SMT} solver for nonlinear theories over the reals},
  author={Gao, Sicun and Kong, Soonho and Clarke, Edmund M},
  booktitle={International conference on automated deduction},
  pages={208--214},
  year={2013},
  organization={Springer}
}

@article{wang2021betacrown,
  title={{Beta-CROWN}: Efficient bound propagation with per-neuron split constraints for neural network robustness verification},
  author={Wang, Shiqi and Zhang, Huan and Xu, Kaidi and Lin, Xue and Jana, Suman and Hsieh, Cho-Jui and Kolter, J Zico},
  journal={Advances in neural information processing systems},
  volume={34},
  year={2021}
}

@inproceedings{althoff2018taylor,
  title={Implementation of {T}aylor models in {CORA} 2018},
  author={Althoff, Matthias and Grebenyuk, Dmitry and Kochdumper, Niklas},
  booktitle={Proc. of the 5th International Workshop on Applied Verification for Continuous and Hybrid Systems},
  year={2018}
}

@inproceedings{chen2013flowstar,
  title={{Flow*}: An analyzer for non-linear hybrid systems},
  author={Chen, Xin and {\'A}brah{\'a}m, Erika and Sankaranarayanan, Sriram},
  booktitle={International Conference on Computer Aided Verification},
  pages={258--263},
  year={2013},
  organization={Springer}
}

@inproceedings{liu2024verifiedclf,
  title={Formally verified physics-informed neural control {L}yapunov functions},
  author={Liu, Jun and Fitzsimmons, Maxwell and Zhou, Ruikun and Meng, Yiming},
  booktitle={2025 American Control Conference (ACC)},
  pages={1347--1354},
  year={2025},
  organization={IEEE}
}

@InProceedings{entesari2026hitab,
  title = 	 {Hierarchical End-to-End {T}aylor Bounds for Complete Neural Network Verification},
  author =       {Entesari, Taha and Fazlyab, Mahyar},
  booktitle = 	 {Proceedings of The 8th Annual Learning for Dynamics and Control Conference},
  pages = 	 {1070--1087},
  year = 	 {2026},
  volume = 	 {331},
  series = 	 {Proceedings of Machine Learning Research},
  publisher =    {PMLR}
}

@inproceedings{shen2026diffreach,
  title={Parallel Differentiable Reachability for Learning
         and Planning with Certified Neural Dynamics
         and Controllers},
  author={Keyi Shen and Glen Chou},
  booktitle={Robotics: Science and Systems},
  year={2026},
  doi={10.15607/RSS.2026.XXII.191}
}

@inproceedings{junnarkar2026learning,
  title={Learning Neural Network Controllers with
         Certified Robust Performance via
         Adversarial Training},
  author={Junnarkar, Neelay and Sonmez, Yasin
          and Arcak, Murat},
  booktitle={IEEE Conference on Decision and Control
             (CDC)},
  year={2026},
  note={To appear},
  eprint={2604.01188},
  archivePrefix={arXiv}
}

\appendix

\section*{Overview of the appendix}
Appendix~\ref{app:train} gives the training procedure in full (the objective, the verifier as oracle, the levels and the box),
Appendix~\ref{app:verify} the verifier (the Taylor-model rules, the bound of the decrease rate, branch and bound, the first- and third-order models and the kernels),
Appendix~\ref{app:local} the proof of local convergence from the core/ Appendix~\ref{app:results} contains further results: the boxes of
Table~\ref{tab:boxfree} and more planes for the cart-pole and the quadrotor. Appendix~\ref{app:cbf} applies the verifier to control barrier functions. Table~\ref{tab:params} lists the main settings with their
symbol in the text, its name in the code and its value.

\section{Training details}\label{app:train}

Table~\ref{tab:compare} compares our approach with that of \citet{li2025zubov}.

\begin{table}[h]
\centering\small
\caption{Our approach and that of \citet{li2025zubov}.}\label{tab:compare}
\resizebox{\textwidth}{!}{\begin{tabular}{@{}lll@{}}\toprule
 & \citet{li2025zubov} & Ours\\\midrule
Networks & controller and Lyapunov function & value network; controller in closed form~\eqref{eq:tanh}\\
Training & two stages (Zubov fit, then CEGIS) & one stage, the verifier as oracle\\
Value targets & PDE residual and short-horizon data & rollouts over seconds~\eqref{eq:target}, fitted through $W=1-e^{-\beta V}$\\
State box & trajectory-guided expansion & ray-estimated enclosure of the training level set\\
Verifier & $\alpha,\beta$-CROWN with Jacobian relaxations & second-order Taylor models on the GPU\\\bottomrule
\end{tabular}}
\end{table}

\subsection{Input cost and the input weight}\label{app:cost}

\paragraph{Smooth bounded-input cost}
For each input, let the normalized action be $s_j=(u_j-u_{{\rm mid},j})/u_{\max,j}$ and the equilibrium input $\rho_j=(u_j^\ast-u_{{\rm mid},j})/u_{\max,j}$. Let $\varphi(s)=\tfrac12[(1+s)\log(1+s)+(1-s)\log(1-s)]$, so that $\varphi'(s)=\operatorname{artanh}(s)$. We use the scaled Bregman divergence
\begin{equation*}
g_j(u_j)=R_j(1-\rho_j^2)u_{\max,j}^2\big[\varphi(s_j)-\varphi(\rho_j)-\varphi'(\rho_j)(s_j-\rho_j)\big].
\end{equation*}
It is nonnegative, satisfies $g_j(u_j^\ast)=0$ and $g_j''(u_j^\ast)=R_j$, and gives the smooth controller~\eqref{eq:tanh} with $y_j^\ast=\operatorname{artanh}(\rho_j)$ and $k_j=[R_j(1-\rho_j^2)u_{\max,j}]^{-1}$.

\paragraph{Input weights}
Starting from $R_j=1/u_{\max,j}^2$, we halve the input weights $R_j$ until the condition number of the LQR matrix $P$ is at most $\kappa_P$, or further halving no longer improves it. This avoids an excessively ill-conditioned local quadratic baseline, whose nearly flat directions can make Lyapunov decrease harder to establish. \paragraph{LQR matrix}
With $A=\partial_x(a(x)+B(x)u^\ast)|_{x=0}$, $B_0=B(0)$, $Q_\sigma=\operatorname{diag}(\sigma_i^{-2})$ and $R=\operatorname{diag}(R_j)$, the matrix $P$ in~\eqref{eq:arch} solves
\[
A^\top P+PA-2PB_0R^{-1}B_0^\top P+Q_\sigma=0,
\]
the continuous-time algebraic Riccati equation with input weight $R/2$ (from $g(u)\approx\frac12(u-u^\ast)^\top R(u-u^\ast)$). Since $\nabla V_\theta(x)=2Px+O(\|x\|^2)$ and $\partial\pi_{V,j}/\partial z_j=-1/R_j$ at the goal, with $z_j=b_j(x)^\top\nabla V_\theta(x)$,, the greedy controller linearizes to the LQR controller $u^\ast-2R^{-1}B_0^\top Px$.

\subsection{The training procedure in full}\label{app:loss}

\paragraph{Initialization and sampling}
We start with $X_0=\{x:|x_i|\le\sigma_i\}$, an empty archive, and no certified candidate ($c^\star=v^\star=0$). We initialize $c_1=\zeta\underline V_\theta(\partial D)$ and determine the initial cap $c_{\rm top}$, and hence $c_2$, from an initial batch in $X_0$. At iteration $k$, the training states are $\mathcal S_k=\mathcal U_k\cup\mathcal F_k\cup\mathcal C_k$. Among $M$ fresh states, a fraction $1-\psi$ is uniform in $X_k$ ($\mathcal U_k$), and a fraction $\psi$ comes from rays ($\mathcal F_k$). Directions are uniform on the sphere after scaling by $\sigma$: $d\propto\sigma\odot z$, $z\sim\mathcal N(0,I)$. Along each ray, 30 bisection steps within $2X_k$ estimate the end $t_d d$ of the origin-connected segment satisfying $V_\theta(td)\le c_{\rm f}$. We sample $x=rt_dd$, with
\[
\log r\sim\operatorname{Unif}\!\left[\tfrac12\log(c_1/c_{\rm f}),\,\log\kappa\right],
\qquad c_{\rm f}=\max\{c_2,(1+\gamma)c^\star\}.
\]
Since $V_\theta(rx)\approx r^2V_\theta(x)$ near the origin, inward scaling approximately spreads samples uniformly in $\log V$ between $c_1$ and $c_{\rm f}$; $r>1$ probes up to $\kappa$ times beyond the ray boundary. The set $\mathcal C_k$ consists of active archived points defined below. We optimize over minibatches of $\mathcal S_k$.

\paragraph{Rollout targets}
For every sampled state, $\hat V$ is the finite-horizon return~\eqref{eq:target}. We use explicit Euler integration at the benchmark step size, or a subdivision when needed for stability, holding the control fixed for each $\Delta t$. Rollouts may leave $X_k$; numerical overflow is treated as an unsuccessful rollout with $\hat V=\infty$, which gives $\hat W=1$ without a separate failure penalty. We compute a shorter-horizon gradient target
\[
\hat g(x)=\nabla_x\!\left[\int_0^h\ell(\xi(t),\tilde u(t))\,dt+V_\theta(\xi(h))\right],
\]
where $\tilde u$ is the input sequence of the greedy rollout, held fixed when differentiating. At an exact optimal solution, the envelope theorem gives $\hat g=\nabla V^\ast$; elsewhere, holding $\tilde u$ fixed is a
stop-gradient approximation that drops the inputs' dependence on $x$. If $\hat V=\infty$, its gradient-fit weight $e^{-\beta\hat V}$ vanishes. The targets are fixed during the following $N_{\rm s}$ Adam steps.

\paragraph{Decrease-loss states}
The objective is~\eqref{eq:loss}. Besides the sampled states, for half of each minibatch we evaluate its decrease penalty at a locally adverse point. We use $K_\omega$ steps of projected sign ascent on $\dot V_\theta$ within $(x\pm\omega\bar x)\cap X_k$. This probes nearby violations that pointwise fitting may miss, without replacing the formal box verification. The penalty is active on $\mathcal H$: the verifier can exempt the core only when it is both contained in $D$ and below $c_1$ (Proposition~\ref{prop:boxes}).

\paragraph{Oracle, candidate level, and archive}
Every $K_o$ iterations, the verifier checks all box conditions in Proposition~\ref{prop:boxes} at the fixed level $c_2$, without lowering it. It returns up to $n_o$ boxes containing a center violation or remaining undecided at the minimum width or near tangency; the search may stop before covering $X_k$ (it processes boxes depth first and has the proof's time limit). Each returned box proposes a level below which it would be excluded: $\chi V_\theta$ at its center for an explicit violation, or $\chi\underline V_\theta$ on the box otherwise. We define $c_{\rm cex}$ as the minimum proposed level, taking $c_2$ if no box is returned. Because the oracle may stop early and its inconclusive boxes need not contain violations, $c_{\rm cex}$ is a heuristic estimate, not a certified threshold.

Only returned boxes whose centers satisfy $V_\theta\le c_2$ enter $\mathcal A$. A new box replaces archived boxes whose centers it contains, and boxes are discarded oldest-first beyond capacity $n_{\mathcal A}$. At each oracle call, $K_\omega$ projected-ascent steps find a point with large $\dot V_\theta$ in each archived box; a box is active if its decrease penalty is positive there. Each iteration draws up to $n_{\mathcal C}$ such points at random for $\mathcal C_k$. Thus, old problematic locations remain available, but only those with current sampled violations receive training weight.

\paragraph{Full-proof selection and rollback}
The inner level is $c_1=\zeta\underline V_\theta(\partial D)$, computed using Taylor bounds on the faces of $D$; containment of the entire core in $D$ is still checked by the full verifier. We estimate $v=\operatorname{vol}\{x\in X_k:V_\theta(x)<c_{\rm cex}\}$ by uniform sampling until $n_{\rm vol}$ hits are obtained (at most $2^{24}$ samples). If $n$ hits were obtained, a full proof is attempted when $v>(1+2/\sqrt n)v^\star$. This test only schedules verification; it is not an acceptance criterion. The proof begins from $c_{\rm cex}$ and may lower the candidate level. It terminates early if the remaining level cannot improve on $v^\star$. A successful certificate replaces $(\theta^\star,X^\star,c^\star,v^\star)$ only if the estimated volume of its certified set is at least $v^\star$. After an unsuccessful attempt, progress is measured at the level reached (zero if it falls to $c_1$). If this volume, or the oracle-based volume when no proof runs, falls below $\delta_{\rm r}v^\star$, we restore the best network and any slow target copy, retaining the archive. No rollback is needed before the first successful proof.

\paragraph{Level and box update}
After each oracle call, $c_{\rm top}=(1-\delta_{\rm top})\max_{x\in\mathcal S_k}V_\theta(x)$ and $c_2=\min\{(1+\gamma)c_{\rm cex},c_{\rm top}\}$. We set $c_{\rm f}=\max\{c_2,(1+\gamma)c^\star\}$. To adapt $X_{k+1}$, we estimate the ray intersections at level $c_{\rm f}$ along $2^{16}$ sampled directions, keep the rays along which the level set closes within $2X_k$, and take
\[
X_{k+1}=\{x:|x_i|\le\bar x_i\},\qquad
\bar x_i=\max\!\left\{\sigma_i,\max_d|t_dd_i|\right\}.
\]
Ray searches are limited to $2X_k$, so each half-width can grow by at most a factor of two per oracle call. This is a sampled enclosure of the origin-connected level-set component, not a guaranteed global enclosure. The final proof is carried out on the saved box $X^\star$, including its faces; no property is asserted beyond that box.

\paragraph{Small-torque pendulum}
For this benchmark, we form both targets $\hat V$ and $\hat g$ using a slow network and greedy controller, updated after each iteration by $\bar V\leftarrow(1-\mu)\bar V+\mu V_\theta$ with $\mu<1$. This reduces spurious bootstrapping at the hanging equilibrium when swing-up takes longer than the target horizon.

\section{Verifier details}\label{app:verify}

We describe the Taylor-model calculations used to bound the
Lie derivative, followed by the bound-tightening and
implementation choices that reduce the number and cost of
branch-and-bound boxes. The effect of each refinement is
reported in Table~\ref{tab:ablation}.

\paragraph{Taylor-model arithmetic}
On a box $\mathcal B=\{x_0+d:|d_i|\le h_i\}$, a
second-order model is $(y_0,L,Q,r)$, representing
$y_0+L^\top d+d^\top Qd$ with an error bounded by $r$
(Definition~\ref{def:tm}). Let
$R_k=\sum_i|L_{k,i}|h_i$ and
$S_k=\sum_{i,j}|Q_{k,ij}|h_ih_j$
for two models indexed by $k\in\{A,B\}$.
Addition is componentwise. Their product has coefficients
\[
y_0=y_{A,0}y_{B,0},\quad L=y_{A,0}L_B+y_{B,0}L_A,\quad
Q=y_{A,0}Q_B+y_{B,0}Q_A+
\tfrac12(L_AL_B^\top+L_BL_A^\top),
\]
and remainder bounded by
\[
\begin{aligned}
&|y_{A,0}|r_B+|y_{B,0}|r_A
+R_AS_B+S_AR_B+S_AS_B\\
&\quad +(R_A+S_A)r_B
+r_A(R_B+S_B+r_B).
\end{aligned}
\]
For a smooth unary function $f$ applied to
$y=y_0+L^\top d+d^\top Qd+\epsilon$,
let $\Delta=R+S+r$ and $I$ enclose $y(\mathcal B)$.
The new coefficients are
\[
y_0'=f(y_0),\quad L'=f'(y_0)L,\quad
Q'=f'(y_0)Q+\tfrac12f''(y_0)LL^\top,
\]
with a valid remainder radius
\[
\begin{aligned}
r'={}&|f'(y_0)|r
+\tfrac12|f''(y_0)|[2R(S+r)+(S+r)^2]\\
&+\tfrac16\max_{t\in I}|f'''(t)|\Delta^3.
\end{aligned}
\]
We bound the derivatives of the supported elementary
functions ($\tanh$, $\operatorname{sech}^2$, $\exp$,
$\log$, reciprocals, $\sin$, $\cos$) using their
extrema on $I$ (the values at the ends of $I$ and at the interior critical points of the derivative). These rules retain
every term of degree at most two and enclose the discarded terms. A model is bounded on the box by
\[
\overline y=y_0+\sum_i\max_{|d_i|\le h_i}(L_id_i+Q_{ii}d_i^2)+\sum_{i\ne j}|Q_{ij}|h_ih_j+r,
\]
each one-dimensional maximum taken at $d_i=\pm h_i$ or at $d_i=-L_i/(2Q_{ii})$ when inside; $\underline y$ is analogous.

\paragraph{Directional derivatives}
Rather than separately enclosing $\nabla V$ and the
dynamics, we propagate the dynamics as directions
through the value network. For our architecture
in~\eqref{eq:arch}, let
$\tilde x=x\oslash\sigma$ and
$s(x)=s_\theta(\tilde x)-s_\theta(0)$.
Writing the network as
$z_1=W_1\tilde x+b_1$,
$z_l=W_l\tanh(z_{l-1})+b_l$, and
$s=W_L\tanh(z_{L-1})+b_L-s_\theta(0)$,
the directional derivative along a vector field
$t(x)$ is obtained from the derivatives $z_l'$ of $z_l$ along $t$:
\[
\begin{aligned}
z_1'&=W_1(t\oslash\sigma),\\
z_l'&=W_l\big(
\operatorname{sech}^2(z_{l-1})
\odot z_{l-1}'\big),\\
\nabla s\cdot t&=
W_L\big(
\operatorname{sech}^2(z_{L-1})
\odot z_{L-1}'\big).
\end{aligned}
\]
Evaluating these recursions in Taylor-model arithmetic
for $t=a$ and each $t=b_j$ preserves their common
dependence on $x$. For a general smooth neural
certificate, the same directional-derivative
construction applies directly to its network output,
without the architecture-specific factorization
$V=He^s$ used below.

\paragraph{Initial bounds on the decrease rate}
For our architecture~\eqref{eq:arch}, writing
$V=He^s$ with $H=x^\top Px$, we use
\[
\begin{aligned}
\nabla V\cdot t
&=e^s(2x^\top Pt+H\nabla s\cdot t),\\
\nabla\log V\cdot t
&=\frac{2x^\top Pt}{H}+\nabla s\cdot t.
\end{aligned}
\]
Both have the same sign where $H>0$; the logarithmic
form avoids bounding $e^s$, which can have a large
remainder. It is used only on boxes where $H$ is
bounded away from zero.

For $\dot V=\nabla V\cdot a+
\sum_j\pi_{V,j}\nabla V\cdot b_j$, we initially
bound each input by its interval range. Since the
rate is affine in the inputs, its maximum over
these independent ranges occurs at a corner.
A second bound evaluates $\pi_V$ as a Taylor model,
retaining its dependence on the state. We take the
tighter valid upper bound. The inputs are always computed from $z_j=\nabla V\cdot b_j$; in the logarithmic form the rate is
$\dot V/V=\nabla\log V\cdot a+\sum_j\pi_{V,j}\nabla\log V\cdot b_j$, which has the sign of $\dot V$. Both forms receive these two
bounds and the S-procedure below (with $\log V-\log c$ in place of $V-c$); the line bound below is applied to the $V$ form only.
A box passes if any bound passes.

\paragraph{Restricting the test to the sublevel set (S-procedure)}
Decrease is required only where $V\le c$, not
throughout every box intersecting the certified set.
For any $\lambda_{\rm S}\ge0$,
\[
\dot V(x)\le
\dot V(x)-\lambda_{\rm S}(V(x)-c)
\qquad\text{when }V(x)\le c.
\]
Thus a box passes the decrease test if
\[
\overline{\dot V-\lambda_{\rm S}(V-c)}(\mathcal B)<0,
\]
subject to the inner-core test in
Proposition~\ref{prop:boxes}.
We test $\lambda_{\rm S}=0$ and
$\lambda_{\rm S}=\lambda_{\rm S}^\ast$, where
\[
\lambda_{\rm S}^\ast\in
\arg\min_{\lambda_{\rm S}\ge0}
\sum_i|L_i^{\dot V}-\lambda_{\rm S}L_i^V|h_i.
\]
This choice reduces the linear variation of the
bounded expression, especially on boxes crossing
$V=c$.

\paragraph{Line bound of the input--gradient product}
For the greedy controller, let
$z_j=\nabla V\cdot b_j$ and
$\pi_{V,j}=\Pi_j(z_j)$, where
$\Pi_j(z)=u_{{\rm mid},j}+
u_{\max,j}\tanh(y_j^\ast-k_jz)$.
Rather than multiply separate bounds for $z_j$
and $\pi_{V,j}$, we bound their product as the scalar
function $\phi_j(z)=z\Pi_j(z)$.

Over the computed range
$[\underline z_j,\overline z_j]$ of width $w_j$,
choose the chord slope $m_j$ and an upper intercept
$\eta_j$ so that
$\phi_j(z)\le m_jz+\eta_j$.
For $w_j>0$, the chord slope is
$m_j=[\phi_j(\overline z_j)-
\phi_j(\underline z_j)]/w_j$.
With $G_j$ the 64 equally spaced grid points, we take
\[
\eta_j=
\max_{z\in G_j}[\phi_j(z)-m_jz]
+\frac{\ell_jw_j}{126},
\]
where
\[
\ell_j=|u_{{\rm mid},j}|+
u_{\max,j}(1+|y_j^\ast|+0.448)+|m_j|
\]
bounds $|\phi_j'(z)-m_j|$ (using $0.448\ge\sup_u|u\operatorname{sech}^2u|$).
The correction bounds the possible increase between
a grid point and its nearest neighbor; when $w_j=0$,
the product is evaluated directly.

This yields another valid Taylor-model upper bound,
\[
\dot V\le
\nabla V\cdot a+\sum_j(m_jz_j+\eta_j),
\]
without separating the two factors.
We retain the tightest of the rate bounds.

\paragraph{Chebyshev interpolation for nonlinear operations}
Taylor expansion about the model center can be loose
when a nonlinear argument varies widely across a box.
For a unary function $f$ with argument range
$I=[\mathrm{lo},\mathrm{hi}]$, midpoint $\mu$ and
width $w$, we also interpolate $f$ by a quadratic
$p$ at the three Chebyshev nodes
$\mu$ and $\mu\pm\sqrt3w/4$.
The interpolation remainder obeys
\[
\max_{t\in I}|f(t)-p(t)|
\le
\frac{\max_{t\in I}|f'''(t)|}{24}(w/2)^3.
\]
Writing $p(y_0+\delta)=p_0+p_1\delta+p_2\delta^2$, the composition parallels the Taylor rule above with $f'(y_0)$,
$\tfrac12f''(y_0)$ replaced by $p_1$, $p_2$ and the constant kept at $f(y_0)$:
\[
r'=|p_1|r+|p_2|[2R(S+r)+(S+r)^2]+\frac{\max_I|f'''|}{24}(w/2)^3+|p_0-f(y_0)|.
\]
(Third-order models use the cubic at four Chebyshev nodes, with error $\max_I|f''''|(w/2)^4/192$.)

For each nonlinear operation we select the Taylor or
Chebyshev model with the smaller certified remainder,
and use interpolation only where $w>10^{-3}(1+|\mu|)$:
on narrower ranges its divided differences lose
float32 accuracy.

\begin{table}[t]
\centering\scriptsize\setlength{\tabcolsep}{4pt}
\caption{The verifier's components, added one at a time
(CUDA kernels, second-order models): boxes and time to
prove the certified level of the seed-1 networks of Table~\ref{tab:boxfree}, one RTX 5090. Every row proves the same level.}
\label{tab:ablation}
\resizebox{\textwidth}{!}{\begin{tabular}{@{}lrrrrrr@{}}\toprule
 & \multicolumn{2}{c}{Van der Pol (2-D)} & \multicolumn{2}{c}{Cart-pole (4-D)} & \multicolumn{2}{c}{Quadrotor (6-D)}\\\cmidrule(lr){2-3}\cmidrule(lr){4-5}\cmidrule(lr){6-7}
Component & Boxes & Time & Boxes & Time & Boxes & Time\\\midrule
Second order, rate over the input ranges & 16.8\,k & 17\,ms & 159.0\,M & 2.7\,s & 16.77\,G & 867\,s\\
+ controller as a Taylor model & 16.1\,k & 16\,ms & 125.6\,M & 2.1\,s & 5.00\,G & 259\,s\\
+ S-procedure (decrease only where $V\le c$) & 21.3\,k & 14\,ms & 87.7\,M & 1.5\,s & 5.72\,G & 297\,s\\
+ line bound of $z\,u(z)$ & 21.2\,k & 14\,ms & 33.3\,M & 600\,ms & 3.57\,G & 188\,s\\
+ Chebyshev interpolation & 15.6\,k & 14\,ms & 16.2\,M & 326\,ms & 1.13\,G & 63.3\,s\\
\bottomrule\end{tabular}
}
\end{table}

\paragraph{Branch and bound}
The initial grid uses half-width $h_0\bar x$,
aligned with the faces of $D$. For an undecided
box, we consider sides at least $\varrho$ times
the widest in normalized units $\sigma$, and bisect
the side contributing most to the bound width,
$|L_j|h_j+\sum_k|Q_{jk}|h_jh_k$.

At minimum half-width $h_{\min}\sigma$, an unresolved box reduces $c$ to
$\chi\underline V(\mathcal B)$, excluding that box
from the candidate region; this happens already at $h_{\rm tan}\sigma$ for a nearly tangent box, whose center rate
satisfies $\dot V(x_0)>-\vartheta\big(|\nabla V\cdot a|+\sum_j|\pi_{V,j}\nabla V\cdot b_j|\big)(x_0)$. Face boxes are treated
alike. A center violating (C1)
similarly reduces $c$ below $V$ at that point,
but the box is further subdivided rather than accepted. Boxes are processed in batches from a stack (depth first).

\paragraph{Numerical margins}
All tests use the relative margin $\varepsilon_{\rm m}$: the value tests compare $(1-\varepsilon_{\rm m})\underline V$ and
$(1+\varepsilon_{\rm m})\overline V$ with the levels, and a decrease bound passes only if
$\overline{\dot V}(\mathcal B)<-\varepsilon_{\rm m}\,s(\mathcal B)$, where
$s(\mathcal B)=\max_{\mathcal B}|\nabla V\cdot a|+\sum_j\max|\pi_{V,j}|\max_{\mathcal B}|z_j|$ (computed from the same bounds, plus
$\lambda_{\rm S}(\max_{\mathcal B}|V|+c)$ for the S-procedure) is the size of the rate's terms; the face test is the same with
the outward velocity. The margin thus scales with the terms, not with their possibly cancelling sum. The computations are
in float32 without directed rounding, so $\varepsilon_{\rm m}$ is not a rigorous bound on rounding errors; in our runs the
PyTorch and CUDA implementations, which evaluate the same models in different operation orders, agree to about $10^{-6}$
relative, two orders of magnitude below $\varepsilon_{\rm m}$.

\paragraph{GPU implementation}
We use three fused CUDA kernels:
(i) tracing the dynamics once into straight-line
Taylor-model operations, with one thread per box;
(ii) evaluating the network and its $1+m$
directional derivatives, with one thread block
per box and neuron-wise parallelism; and
(iii) evaluating the rate tests, with one thread
per box. Network models are exchanged through
shared memory.

On the quadrotor network of Table~\ref{tab:bounds}, the proof processes $8.2\cdot10^8$
boxes in 45\,s, about 55\,ns per box.
First-order models require 15.6 times as many
boxes (Table~\ref{tab:bounds}), while reverse-mode differentiation was slower
and produced looser bounds. The reported kernels use
single precision with the comparison margin
$\varepsilon_{\rm m}$ of Table~\ref{tab:params}.

\section{Local convergence from the core}\label{app:local}

Theorem~\ref{thm:cert} guarantees that trajectories
from $\Omega_c$ enter and remain in the core
$\{V_\theta\le c_1\}\cap X$. To establish convergence
to the origin, we certify that this core lies within
an ellipsoid where $H(x)=x^\top Px$ is a strict
Lyapunov function.

\begin{lemma}\label{lem:local}
Let $E_\rho=\{x:H(x)\le\rho\}$ and
$J(x)=\partial F_\pi(x)/\partial x$.
If $J(x)^\top P+PJ(x)\prec0$ throughout a box
containing $E_\rho$, then $E_\rho$ is forward
invariant and all trajectories starting in it
converge exponentially to the origin.
\end{lemma}
\begin{proof}
Since $F_\pi(0)=0$, we have
$F_\pi(x)=\int_0^1 J(tx)x\,dt$.
The segment $\{tx:t\in[0,1]\}$ lies in the box
for every $x\in E_\rho$. By compactness, there
exists $\mu>0$ such that
\[
\dot H(x)
=x^\top\!\left[\int_0^1
(J^\top P+PJ)(tx)\,dt\right]x
\le-\mu\|x\|^2
\le-\frac{\mu}{\lambda_{\max}(P)}H(x).
\]
Thus $E_\rho$ is invariant and convergence is
exponential.
\end{proof}

At the origin, $J(0)=A-2B_0R^{-1}B_0^\top P$, so
$J(0)^\top P+PJ(0)=-Q_\sigma-2PB_0R^{-1}B_0^\top P\prec0$
by the Riccati equation (Appendix~\ref{app:cost}). Unlike the decrease
condition for $V_\theta$, this inequality has
a strict margin at the equilibrium.

\paragraph{Containing the core.}
Let $s(x)$ denote the exponent in~\eqref{eq:arch},
and let $\underline s(D)$ be its certified lower
bound on $D$. Since the core lies in $D$ by (C3),
every point in the core satisfies
\[
H(x)=V_\theta(x)e^{-s(x)}
\le c_1e^{-\underline s(D)}.
\]
Moreover, $H$ is convex, so its maximum over
the box $D$ occurs at a corner. We therefore set
\[
\rho=\min\left\{
c_1e^{-\underline s(D)},
\max_{v\in\operatorname{vert}(D)}v^\top Pv
\right\},
\]
which guarantees that the core lies in $E_\rho$.

\paragraph{Verifying local convergence.}
We enclose $J$ on boxes using forward-mode
Taylor-model differentiation, including the
second derivatives of $V_\theta$ required by
the greedy controller. Let
$J\in[J_c-J_r,J_c+J_r]$ and $P=C^\top C$.
Defining
\[
A_c=CJ_cC^{-1},\qquad
A_r=|C|J_r|C^{-1}|,
\]
Weyl's inequality gives the sufficient condition
\[
\lambda_{\max}(A_c+A_c^\top)
+\|A_r+A_r^\top\|_2<0.
\]
We check this condition by subdividing a box
enclosing $E_\rho$, discarding subboxes certified
to lie outside the ellipsoid. For all reported
certificates, verification succeeds with at most
32 boxes and within 1\,s. Together with Theorem~\ref{thm:cert}, this proves
that every certified $\Omega_c$ lies within the
region of attraction of the origin.

\section{Further results}\label{app:results}

\subsection{Boxes and further planes}\label{app:boxes}
\begin{figure}[h]
\centering
\includegraphics[width=\textwidth]{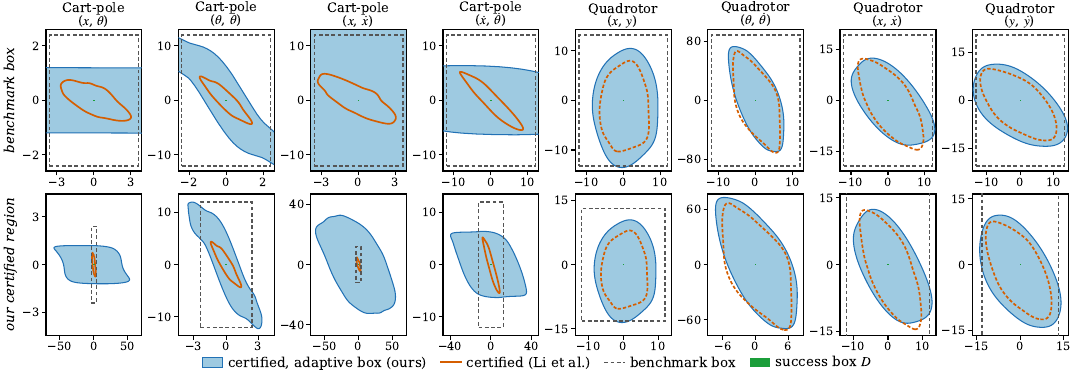}
\caption{Cart-pole and planar quadrotor: four planes through the goal each (the other states zero). Top: the benchmark box. Bottom:
the box enclosing our certified region. Same networks and legend as Figure~\ref{fig:boxfree}.}\label{fig:slices}
\end{figure}

Table~\ref{tab:boxes} lists, for each system, the benchmark box, the cost units, the box $X$ chosen by training, the extent of the
certified set $\Omega_c$ within it, and the proof. By construction, $X$ is the smallest box containing the sampled closing ray intersections with the training level set and the initial box (Section~\ref{sec:box}); this does not ensure global containment of $\{V_\theta\le c_{\rm f}\}$.
Figure~\ref{fig:slices} shows four planes through the goal for the cart-pole and the quadrotor, with the networks of
Table~\ref{tab:boxfree}.

\begin{table}[t]
\centering\scriptsize\setlength{\tabcolsep}{3.5pt}
\caption{Boxes (half-widths) and proofs of Table~\ref{tab:boxfree}.}\label{tab:boxes}
\resizebox{\textwidth}{!}{\begin{tabular}{@{}lllllrrr@{}}\toprule
System & Benchmark box & Units $\sigma$ & Adaptive box $X$ & Extent of $\Omega_c$ & $c$ & Boxes & Proof\\\midrule
Van der Pol & (4.8, 10.8) & (4.8, 10.8) & (11, 107) & (10.7, 100) & 13.9 & 15.6\,k & 14\,ms\\
Double integrator & (26.4, 9.6) & (26.4, 9.6) & (57{,}411, 176) & (57{,}411, 152) & 1.2e+08 & 13.8\,k & 21\,ms\\
Pendulum, large torque & (20, 100) & (20, 100) & (24{,}565, 9{,}116) & (23{,}174, 9{,}014) & 3.31e+07 & 7.5\,M & 385\,ms\\
Pendulum, small torque & (19.2, 64.8) & (19.2, 64.8) & (275, 767) & (275, 764) & 77.1 & 64.4\,k & 19\,ms\\
Path tracking, large torque & (10, 10) & (10, 10) & (7{,}825, 490) & (7{,}768, 473) & 2.75e+08 & 1.7\,M & 100\,ms\\
Path tracking, small torque & (10, 10) & (10, 10) & (14{,}493, 741) & (14{,}493, 680) & 7.01e+08 & 6.7\,M & 357\,ms\\
Cart-pole (4-D) & (3.6, 2.4, 12, 12) & (28.8, 2.4, 24, 12) & (69.1, 4.72, 47.1, 13.7) & (64.1, 4.04, 42.8, 12.3) & 3.24 & 16.2\,M & 322\,ms\\
Planar quadrotor & (12, 13.2, 12, 19.2, 20.4, 88.8) & (5, 6, 4, 8, 8, 30) & (15.3, 19.1, 17, 21.2, 19.9, 106) & (14.4, 17.4, 15.3, 20, 18.2, 97.1) & 4.47 & 1.13\,G & 63.4\,s\\
\bottomrule\end{tabular}
}
\end{table}

\clearpage
\section{Control barrier functions}\label{app:cbf}
 The verifier needs only the certificate as a network, the dynamics as
code and the condition. We added the control barrier function condition of \citet{vertovec2025lbp}, a
certificate $h$ (a plain tanh network) with a free bounded input:
\begin{itemize}\setlength{\itemsep}{1pt}
\item wherever $h\ge0$: $\sup_{u\in U}\nabla h\cdot\big(f(x)+g(x)u\big)+\alpha h\ge0$;
\item on the unsafe set: $h<0$.
\end{itemize}
On a box the supremum is bounded below by the better of two admissible inputs: a constant corner of $U$, and the greedy
feedback $u_{\rm mid}+u_{\max}\tanh(\kappa\,\nabla h\cdot g)$, which follows the sign change of $\nabla h\cdot g$. Unsafe sets are
tested exactly (boxes, discs, their unions and complements) or through their defining function in Taylor arithmetic. Their
verifier bounds the gradient of $h$ by linear bound propagation and the dynamics by first-order Taylor expansions, and combines
them by McCormick relaxations, on simplices and on the GPU. Table~\ref{tab:lbp} runs both on their released networks and dynamics
(their code, unchanged, evaluated in our Taylor arithmetic), in the same environment and precision (float32), with their default
settings and each run in a fresh process; our side is the PyTorch form of the verifier, without the fused kernels.
\begin{itemize}\setlength{\itemsep}{1pt}
\item On every benchmark both prove, ours is 2.6--81 times faster. The regions are comparable in number (fewer in 2-D, more on
Barrier~4), but each costs about two orders of magnitude less: one forward pass along $f$ and the $g_j$ instead of linear bounds on
every partial derivative.
\item Both fail on the two high-order networks, where their verifier also reports counterexamples.
\end{itemize}

\begin{table}[h]
\centering\scriptsize\setlength{\tabcolsep}{3.5pt}
\caption{Control barrier functions of \citet{vertovec2025lbp} (their released networks, dynamics, input bounds,
$\alpha=1$ and unsafe sets): their verifier and ours (PyTorch, no fused kernels), same environment, float32, one RTX 5090. $n$:
state dimension, $m$: inputs. Regions: simplices (theirs) or boxes (ours) examined. Ours stops at 600\,s. $^\ast$Not a valid
proof: sampled states violate the condition (12\% of $8.3\cdot10^5$ samples).}\label{tab:lbp}
\resizebox{\textwidth}{!}{\begin{tabular}{@{}lcclcrrcrrr@{}}\toprule
 & & & & \multicolumn{3}{c}{Vertovec et al.} & \multicolumn{3}{c}{Ours} & \\\cmidrule(lr){5-7}\cmidrule(lr){8-10}
Benchmark & $n$ & $m$ & Network & Result & Regions & Time & Result & Boxes & Time & Speed-up\\\midrule
Barrier 1 & 2 & 0 & 128-256-128 & proved & 9.1\,k & 23.6\,s & proved & 1.7\,k & 290\,ms & 81.2$\times$\\
Barrier 2 & 2 & 0 & 64-64 & proved & 1.4\,k & 580\,ms & proved & 0.7\,k & 222\,ms & 2.6$\times$\\
Barrier 3 & 2 & 0 & 64-64 & proved & 3.6\,k & 1.4\,s & proved & 1.6\,k & 247\,ms & 5.7$\times$\\
Simple 2-D & 2 & 2 & 64-64-8 & proved & 4.6\,k & 1.8\,s & proved & 1.2\,k & 258\,ms & 7.0$\times$\\
High-order 2-D & 2 & 1 & 64-64 & fails & 4.1\,k & 1.0\,s & fails & 14.3\,k & 396\,ms & --\\
Barrier 4 & 3 & 0 & 64-64 & proved & 25.4\,k & 6.3\,s & proved & 350.1\,k & 2.1\,s & 3.0$\times$\\
High-order 4-D & 4 & 1 & 64-64 & fails & 336.7\,k & 69.5\,s & fails & 437.5\,M & 600\,s & --\\
Cart-pole & 4 & 1 & 64-64 & proved$^\ast$ & 3.0\,M & 697\,s & fails & 358.4\,M & 600\,s & --\\
\bottomrule\end{tabular}
}
\end{table}
\clearpage
\section{Hyperparameters}\label{app:params}
Table~\ref{tab:params} lists the main settings under their names in the code (\texttt{config.py}), with the symbol used in the text
where there is one. All systems use the same values except where noted.

\begin{table}[h]
\centering\scriptsize\setlength{\tabcolsep}{4pt}
\caption{Settings, grouped as in \texttt{config.py}.}\label{tab:params}
\begin{tabular}{@{}llll@{}}\toprule
Name & Symbol & Value & Meaning\\\midrule
\multicolumn{4}{@{}l}{\emph{model}}\\
\texttt{width}, \texttt{depth} & & 128, 3 (2-D); 64, 2 (4-D, 6-D) & tanh MLP $s_\theta$: width, hidden layers\\
\multicolumn{4}{@{}l}{\emph{cost and success box}}\\
\texttt{x\_q} & $\sigma$ & $X_{\rm b}$ (cart-pole, quadrotor: Table~\ref{tab:boxes}) & units of the state cost\\
\texttt{max\_cond} & $\kappa_P$ & $10^3$ & cap on the condition number of $P$\\
\texttt{success\_tol} & $\varepsilon_D$ & 0.01 & success box $D=\varepsilon_D X_{\rm b}$ (quadrotor: $\varepsilon_D\sigma$)\\
\texttt{core\_factor} & $\zeta$ & 0.9 & $c_1$ relative to the lower bound of $V_\theta$ on $\partial D$\\
\multicolumn{4}{@{}l}{\emph{train: states and targets}}\\
\texttt{rounds} & $N$ & 600 & iterations\\
\texttt{n\_states} & $M$ & 262{,}144 & fresh states per iteration\\
\texttt{focus} & $\psi$ & 0.5 & share of level states\\
\texttt{sampler} & & \texttt{rays} & level states and box (Section~\ref{sec:box})\\
\texttt{kappa} & $\kappa$ & 2 & level states up to $\kappa\times$ the level set\\
\texttt{target\_horizon} & $T$ & 3.0\,s & rollout horizon\\
\texttt{hold} & $\Delta t$ & 0.02\,s & input held constant\\
\texttt{costate\_holds} & $h/\Delta t$ & 5 & gradient-target horizon $h$\\
\texttt{target\_rate} & $\mu$ & 1.0 (0.1: small-torque pendulum) & slow target copy (1: none)\\
\multicolumn{4}{@{}l}{\emph{train: loss}}\\
\texttt{tau} & $\tau$ & 0.7 & asymmetry of the value fit\\
\texttt{alpha} & $\alpha$ & 0.5 & decrease margin\\
\texttt{decrease\_weight} & $\lambda$ & 30 & weight of the decrease term\\
\texttt{box}, \texttt{box\_steps} & $\omega$, $K_\omega$ & 0.02, 5 & worst point of the box $x\pm\omega\bar x$\\
\texttt{box\_step} & & 0.5 & ascent step (relative to the box half-width)\\
\multicolumn{4}{@{}l}{\emph{train: optimization}}\\
\texttt{steps\_per\_round} & $N_{\rm s}$ & 100 & Adam steps per iteration\\
\texttt{batch} & & 65{,}536 & minibatch size\\
\texttt{lr}, \texttt{lr\_end} & & $10^{-3}$, $10^{-4}$ & cosine schedule\\
\multicolumn{4}{@{}l}{\emph{train: oracle, levels and acceptance}}\\
\texttt{oracle\_every} & $K_o$ & 2 & iterations between oracle calls\\
\texttt{oracle\_boxes} & $n_o$ & 8192 & boxes recorded per oracle call\\
\texttt{archive\_max} & $n_{\mathcal A}$ & $2^{21}$ & archived boxes\\
\texttt{counterexamples} & $n_{\mathcal C}$ & 32{,}768 & counterexample states per iteration\\
\texttt{band\_growth} & $\gamma$ & 0.25 & band top $c_2=(1+\gamma)\,c_{\rm cex}$\\
\texttt{top\_margin} & $\delta_{\rm top}$ & $10^{-3}$ & cap $c_{\rm top}$ below the largest $V_\theta$ of the states\\
\texttt{vol\_hits} & $n_{\rm vol}$ & 1000 & samples inside for a volume estimate\\
\texttt{rollback\_tol} & $\delta_{\rm r}$ & 0.5 & roll back below $\delta_{\rm r}$ times the best volume\\
\multicolumn{4}{@{}l}{\emph{verify}}\\
\texttt{h0} & $h_0$ & 0.0625 & initial half-width ($\times\bar x$)\\
\texttt{h\_min} & $h_{\min}$ & $2\cdot10^{-5}$ & minimum half-width ($\times\sigma$)\\
\texttt{h\_tangent}, \texttt{tangent} & $h_{\rm tan}$, $\vartheta$ & $5\cdot10^{-4}$ ($\times\sigma$), $10^{-3}$ & early stop for near-tangent boxes\\
\texttt{lower} & $\chi$ & 0.999 & factor when lowering $c$\\
\texttt{eps} & $\varepsilon_{\rm m}$ & $10^{-4}$ & relative margin of comparisons\\
\texttt{aspect} & $\varrho$ & 0.25 & splittable sides ($\ge\varrho\times$ widest)\\\bottomrule
\end{tabular}
\end{table}

\end{document}